\documentclass[reprint,aps,prd,nobibnotes,nofootinbib,onecolumn,preprintnumbers]{revtex4-2} 

\usepackage{amsmath}
\usepackage{amssymb}
\usepackage{graphicx}
\usepackage{fullpage}
\usepackage{hyperref}

\usepackage{color}
\definecolor{darkblue}{rgb}{0,0,0.5}

\allowdisplaybreaks

\begin{document}

\preprint{CERN-TH-2026-328}
\title{\vspace*{0.5cm}Precision Jet Flavor Tagging with Massive Quarks}%

\author{Andrew J.~Larkoski}%
\email{larkoski@aps.org}
\affiliation{American Physical Society, Hauppauge, New York 11788, USA}

\author{Daniel Reichelt}%
\email{d.reichelt@cern.ch}
\affiliation{Theoretical Physics Department, CERN, CH-1211 Geneva, Switzerland}


\date{\today}%

\begin{abstract}
\noindent The Winner-Take-All (WTA) jet flavor algorithm is a perturbatively calculable jet flavor definition that maintains the exact kinematics of the jet of interest.  We extend previous theoretical analyses of WTA flavor to jets with massive quarks.  We present predictions for the cross section of WTA bottom flavored jets at the LHCb experiment, resummed to next-to-leading logarithmic accuracy and matched to next-to-leading order.
\end{abstract}

\maketitle
\vspace{-0.5cm}

\tableofcontents

\section{Introduction}

The standard, though na\"ive, picture of jet production in perturbative quantum chromodynamics (QCD) is that there is some progenitor parton produced at high energy that subsequently undergoes an evolution to split and emit more and more partons, down to a low scale of about 1 GeV.  Below this scale, colored partons arrange themselves into hadrons, which can ultimately be measured in experiment.  The type or flavor of the initiating parton governs the subsequent evolution and corresponding structure of the jet; the mass, color representation, spin, etc., of the initiating parton is imprinted on the energy distribution of measured particles.  Of course, the initiating parton is not directly observable, and this simple picture of a single particle initiating a jet is only true at the lowest perturbative order, but it nevertheless organizes a way to think about jets and their properties.

With this motivation, one would hope to define the type or flavor of a jet itself, with some map from the measured partons or particles onto a meaningful partonic flavor. From conservation laws, one would expect that the quantum numbers of the initiating parton are faithfully transmitted  to the particles in the jet, at least in perturbation theory, but jets are finite but restricted sized objects and partons can radiate anywhere on the celestial sphere.  A first attempt at a perturbative jet flavor definition would be through a flavor sum of all partons in the jet, but this fails to be infrared and collinear (IRC) safe, and hence calculable in perturbation theory, starting at next-to-next-to-leading order \cite{Banfi:2006hf}.  Nevertheless, with a bit more care, many IRC safe jet flavor definitions can and have been constructed \cite{Banfi:2006hf,Banfi:2007gu,Caletti:2022hnc,Caletti:2022glq,Czakon:2022wam,Gauld:2022lem,Caola:2023wpj,Larkoski:2025afg,Generet:2025gdy} and a community review of various definitions and their comparison has been presented \cite{Behring:2025ilo}.  Many of these jet flavor definitions are now also included in {\sc FastJet} as plugins \cite{Cacciari:2011ma}.

Experimentally, however, partons are not observed and so a partonic flavor cannot be assigned to jets in general.  However, for the case of heavy flavor production, bottom and possibly charm, heavy hadrons can be observed and identified to contain heavy quarks and so provides a handle in connecting observables to partonic flavor, at least in this case.  Many recent precision studies have been presented for heavy flavor jet cross sections \cite{Gauld:2020deh,Czakon:2020coa,Catani:2020kkl,Buonocore:2022pqq,Czakon:2022khx,Gehrmann-DeRidder:2023gdl,Mazzitelli:2023znt,Gauld:2023zlv,Biello:2024pgo,Mazzitelli:2024ura,Generet:2025bqx,Gauld:2026tjk}, with some very recent calculations incorporating some of the recent jet flavor definition proposals. 

There has still been a bit of a mismatch between what theorists and experimentalists define as a bottom flavor jet, and this has limited direct comparison of measurements with predictions.  The first experimental analysis that measured jets with a theoretically-tractable jet flavor algorithm was by the LHCb collaboration \cite{LHCb:2025tvf}.  This analysis employed the Winner-Take-All (WTA) jet flavor algorithm \cite{Caletti:2022glq} to identify bottom-flavored jets, through corresponding decays of bottom hadrons.  The WTA flavor algorithm first reclusters a jet using the WTA recombination scheme \cite{Bertolini:2013iqa,Larkoski:2014uqa}, which is an IRC safe way to track the hardest particle in a jet. The WTA flavor of a jet is the flavor of the particle that lies along the direction of the jet axis as defined through WTA recombination (or as the net flavor of partons within some small radius of that axis).  A desired feature of the WTA flavor algorithm is that the net kinematics of the jet are completely unchanged as no reclustering of the entire event is needed.  At the Large Hadron Collider (LHC), where the anti-$k_T$ algorithm \cite{Cacciari:2008gp} is used nearly ubiquitously to find jets, the WTA jet flavor algorithm therefore returns anti-$k_T$ jets with their exact kinematics, but with an additional piece of information: a flavor label.

Several previous publications have studied the theoretical features of WTA flavor, including establishing a factorization theorem for resummation of logarithms of the large ratio of the jet's energy scale to the WTA subjet size, at which flavor is defined \cite{Larkoski:2023upz}. In this paper, we bring together these previous results and present some new theoretical results necessary for WTA flavor with massive quarks. This then enables precision prediction of the WTA bottom flavor cross section, ultimately at next-to-leading logarithmic (NLL) accuracy matched to next-to-leading order (NLO).  With these results, a direct comparison with experimental measurement of the WTA bottom flavor cross section is then possible, which we look forward to in the near future.

The outline of this paper is as follows. We review the WTA jet flavor algorithm in Sec.~\ref{sec:wtaflav} and the corresponding factorization theorem for resummation of large logarithms of the $k_\perp$ scale at which flavor is defined in Sec.~\ref{sec:factth}.  For predictions with massive quarks, we will need some new calculations of massive jet functions, which we present in Sec.~\ref{sec:massivejet}.  Predictions of the bottom WTA flavor cross section relevant for the kinematics selected by the LHCb experiment are presented in Sec.~\ref{sec:resumpred}.  We conclude in Sec.~\ref{sec:concs}.  Appendices collect all ingredients necessary for resummation of the WTA flavor jet function through next-to-leading logarithmic accuracy.

\section{Review of WTA flavor}\label{sec:wtaflav}

We begin with a review of the WTA jet flavor algorithm that we use here.  As discussed in some earlier papers, the definition we employ here differs slightly from its original definition \cite{Caletti:2022glq}, mostly for practical considerations in higher-order perturbative calculations.  The algorithm for the WTA flavor of a jet we use is:
\begin{enumerate}
\item Cluster jets in your event with any algorithm.  For practical applications to LHC physics, this will essentially always be the anti-$k_T$ algorithm \cite{Cacciari:2008gp}.  The jets in your ensemble selection will have some transverse momentum $p_{T,J}$ with respect to the colliding beam axis and jet radius $R$.

\item On your jet of interest, recluster the particles in the jet with the $k_T$ algorithm \cite{Catani:1993hr,Ellis:1993tq} with the WTA recombination scheme \cite{Bertolini:2013iqa,Larkoski:2014uqa}.

\item From the branching history established by the $k_T$ algorithm with WTA reclustering, start at the trunk of the branching tree and decluster, always following the harder branch, until the relative transverse momentum of the branch falls below a threshold $k_\perp$.  At that point, terminate and record all particles that are constituents of the hard subjet that remains.

\item Determine the flavor of the hard subjet by a sum of the flavors of the partons in the jet.  This net flavor is then defined to be the WTA flavor of the jet.
\end{enumerate}
In the final step, summing together the flavors of partons is rather ambiguous, and there are a few prescriptions that are used, especially for application to experiment.  The flavor can be considered a vector quantity with orthogonal directions of (up), (down), etc.  Each quark (anti-quark) in that final hard subject contributes $+1$ $(-1)$ to that entry of the flavor vector.  If the net flavor vector is the $\vec 0$ vector, then the WTA flavor of the jet is gluon flavored.  Note that this definition can allow for non-partonic WTA flavor prescriptions, like a jet having net $(ud)$ flavor, say.

Additionally, in consideration of experimental limitations, there are proposals that massive quark flavor should be defined modulo 2, to account for the possibility of neutral hadron oscillations \cite{Behring:2025ilo}.  We will employ this prescription in this paper, simply identifying a jet as WTA ``bottom'' flavor (with no sign) if it contains a bottom or anti-bottom, as defined through the algorithm above.

We will go a bit further as well to connect most directly with the practical flavor identification employed in experiment \cite{LHCb:2025tvf}.  According to the WTA algorithm, if a bottom and anti-bottom quark both lie in the identified hard subjet region, their flavors cancel and the jet would be identified as ``gluon'' flavor.  However, bottom quarks are of course massive, and we could also in principle simply observe that the hard subjet has a mass around $2m_b\sim 10$ GeV, which would be indicative of the presence of a bottom quark pair.  However, in experiment, bottom quarks are inferred from bottom hadrons, which are further identified through their decays to other hadrons.  LHCb, for example, identifies bottom quarks through the decays $B^\pm \to J/\psi(\to \mu^+\mu^-)\, K^\pm$, which has branching ratio of about $6\times 10^{-5}$ \cite{ParticleDataGroup:2026mpi}.  The likelihood of two bottom mesons forming within the hard subjet and both decaying through the LHCb observable mode is therefore highly suppressed.  So, despite the observable mass of a bottom quark, we will work with the prescription that the net flavor of a bottom and anti-bottom quark pair is 0 (gluon).

\section{Factorization theorem for bottom quark WTA flavor}\label{sec:factth}

In this section, we review factorization of WTA flavor.  The factorization theorem, results from the literature, and new results we present later will enable resummation of large logarithms of the ratio of the WTA flavor scale $k_\perp$ to the hard jet scale at next-to-leading logarithmic (NLL) accuracy.

The most interesting regime of WTA flavor of a jet is when the cutoff scale $k_\perp$ that defines the size of the hard subjet region that contains the WTA axis is comparable to the bottom mass $m_b$, and both are parametrically smaller than the hard scale of the jet, the product of its transverse momentum $p_{T,J}$ and jet radius $R$.  In this regime, the dynamics of the final state factorize, and the cross section for WTA bottom jet flavor can be expressed as \cite{Larkoski:2023upz}
\begin{align}
\sigma_{pp\to b} = \sum_j H_{pp\to j}\left(\{p_{T,J},R\};\mu^2\right)J_{j\to b}\left(\mu^2;k_\perp^2,m_b^2\right) + {\cal O}\left(\{k_\perp^2,m_b^2\}/(p_{T,J} R)^2\right)\,.
\end{align}
In this expression, $H_{pp\to j}\left(\{p_{T,J},R\};\mu^2\right)$ is the hard function that depends on the jet transverse momentum $p_{T,J}$ and radius $R$ (among other scales), evaluated at the renormalization scale $\mu$.  The hard function defines the production of a jet with flavor $j$ at the scale $\mu$.  The jet function $J_{j\to b}\left(\mu^2;k_\perp^2,m_b^2\right)$ describes the collinear evolution of a jet with flavor $j$ at scale $\mu$ into a jet with flavor $b$ at the low scale $k_\perp$.  Because the bottom quark is massive, the jet function will also have dependence on $m_b$.  We also sum over all possible intermediate jet flavors $j$.  Corrections to this factorization are suppressed by powers of the low scales divided by the high jet scales.

Through one-loop order, the hard function can be expressed as
\begin{align}
H_{pp\to j}\left(\{p_{T,J},R\};\mu^2\right) = \sigma_{pp\to j}^{(0)} + \frac{\alpha_s(\mu^2)}{2\pi}\left(\sum_k\sigma_{pp\to k}^{(0)}
\gamma^{(1)}_{k\to j}\log\frac{p_{T,J}^2 R^2}{\mu^2}+\sigma_{pp\to j}^{(1)}
\right)+{\cal O}(\alpha_s^2)\,.
\end{align}
The running coupling $\alpha_s(\mu^2)$ is evaluated at the renormalization scale, $\sigma_{pp\to j}^{(n)} $ is the contribution to the cross section at relative order $\alpha_s^n$, evaluated at the renormalization scale $\mu = p_{T,J}R$, and $\gamma^{(1)}_{k\to j}$ is the coefficient of the one-loop anomalous dimension.  The fact that the observable cross section must be independent on the renormalization scale means that we are free to choose it for convenience.  To isolate large logarithms in the jet function, which is universal because collinear divergences are universal, in practice we will fix $\mu \equiv p_{T, J}R$.  As we will discuss later, we can extract the cross sections $\sigma_{pp\to j}^{(n)} $ from fixed-order predictions.  For resummation at NLL accuracy, only $\sigma_{pp\to j}^{(0)} $ and $\sigma_{pp\to j}^{(1)} $ are needed.

With $\mu = p_{T,J}R \gg k_\perp$, the large logarithms in the jet function $J_{j\to b}\left(\mu^2;k_\perp^2,m_b^2\right)$ must be resummed to all orders in $\alpha_s$.  The renormalization group equations that the jet functions satisfy are presented and solved for NLL resummation in App.~\ref{app:jetfunctionRGsol}, and all necessary anomalous dimensions, constants, and $\beta$-function coefficients are summarized in App.~\ref{app:summanom}.  As the resulting expressions are exceedingly long, we do not present them in this section.  However, as with the hard function, their expansion through one-loop order is illuminating.  The general expression of the jet function through one-loop order is
\begin{align}
J_{j\to b}\left(\mu^2;k_\perp^2,m_b^2\right) = \delta_{jb} + \frac{\alpha_s(\mu^2)}{2\pi}\left(
\gamma_{j\to q}^{(1)}\log\frac{\mu^2}{k_\perp^2} + c_{j\to b}^{(1)}
\right)+{\cal O}(\alpha_s^2)\,.
\end{align}
The tree-level jet function is only non-zero if the initial flavor at the scale $\mu$ is bottom $b$.  Factorization enforces that the anomalous dimension $\gamma_{j\to q}^{(1)}$ is the same quantity that appears in the hard function and is independent of the mass of the bottom.  That is, this anomalous dimension describes the transition from massless jet flavor $j$ at the scale $\mu$ to that of a massless quark $q$ at the scale $k_\perp$.  The low-scale constant $c_{j\to b}^{(1)}$ has no large ratios of scales, but in general depends on the ratio $m_b^2/k_\perp^2\sim 1$.  The massless constant at one-loop was calculated in Ref.~\cite{Larkoski:2023upz}, and we present the massive contributions in Sec.~\ref{sec:massivejet}.

Combining these results, the product of the hard and jet functions through one-loop order is
\begin{align}\label{eq:factexp}
\sum_j H_{pp\to j}\left(\{p_{T,J},R\};\mu^2\right)J_{j\to b}\left(\mu^2;k_\perp^2,m_b^2\right)  &= \sigma_{pp\to b}^{(0)}  \\
&\hspace{-1cm}+ \frac{\alpha_s}{2\pi}\sigma_{pp\to b}^{(1)} + \frac{\alpha_s}{2\pi}\sum_j \sigma_{pp\to j}^{(0)}\left(\gamma_{j\to q}^{(1)}\log\frac{p_{T,J}^2R^2}{k_\perp^2}+c_{j\to b}^{(1)}\right)+{\cal O}(\alpha_s^2)\,.  \nonumber
\end{align}
This is independent of the renormalization scale through this order, as required for consistency of the factorization.

\subsection{Prescription for matching to fixed-order}

This factorization theorem holds at leading power in the small hard subjet scale $k_\perp$ or bottom mass, but for a description accurate on all of phase space, it needs to be matched to fixed-order predictions.  The first part of that is that is evaluation of the hard function as needed for resummation of fixed logarithmic accuracy in the factorization theorem.  WTA flavor jet function anomalous dimensions have been calculated to two-loops \cite{Larkoski:2024nub}, which enables resummation at NLL accuracy.  Consistent resummation at this accuracy requires a hard function evaluated through one-loop order; in particular, the quantities $\sigma_{pp\to j}^{(0)}$ and $\sigma_{pp\to j}^{(1)}$, for all partonic flavors $j$.  The tree-level contribution $\sigma_{pp\to j}^{(0)}$ is straightforward to evaluate with standard event generators through calculation of the leading-order cross section for $pp\to j$ production, with the appropriate kinematic constraints imposed.

The one-loop contributions $\sigma_{pp\to j}^{(1)}$ are a bit trickier.  Consider first the case when $j$ is a massless parton, a gluon or light quark.  In that case, one can directly use the expansion of the factorization theorem through one-loop of Eq.~\ref{eq:factexp}.  For a general flavor $j$, this equation is modified by the replacement $b\to j$.  With a next-to-leading order (NLO) event generator, compute the WTA flavor cross sections with given jet kinematics and a very small value of the hard subjet scale, $k_\perp$.  In this regime, power corrections to the factorization theorem are small and negligible, and the fixed-order cross section can be described by Eq.~\ref{eq:factexp} itself.  One-loop anomalous dimensions and constants are all known, and so one can simply subtract known quantities to isolate the one-loop contribution $\sigma_{pp\to j}^{(1)}$.

This procedure won't work for the one-loop bottom contribution $\sigma_{pp\to j}^{(1)}$, because of the presence of the mass, $m_b$.  Even working with $k_\perp = 0$, there are still power corrections in $m_b$ that are non-zero and are not controlled in this limit.  However, we can instead use the sum rule for the cross section.  The total cross section for jet production at next-to-leading order $\sigma^\text{(NLO)}$ is straightforward to evaluate in an event generator.  Further, any jet will have some partonic WTA flavor, so the sum over all possible WTA flavors $f$ just returns the total cross section:
\begin{align}
\sigma^\text{(NLO)} = \sum_f \sigma_{pp\to f} =\sum_{j,f} H_{pp\to j}\left(\{p_{T,J},R\};\mu^2\right)J_{j\to f}\left(\mu^2;k_\perp^2,m_b^2\right)\,.
\end{align}
Note that there are no power corrections to this sum rule.  Every jet must have some WTA flavor prescription; power corrections can only shift around possible flavors.\footnote{We are assuming that $k_\perp$ is sufficiently small so that non-partonic flavors are negligible and only partonic flavors need to be considered.  Through next-to-leading order, non-partonic flavor prescriptions, like $(ud)$ in which an up and down quark both lie in the hard subject, are power suppressed by $k_\perp$ because they have no collinear singularity.}  Under collinear evolution, an initial flavor $j$ turns into some final state flavor $f$, and so the sum over all final state flavors of the jet function just returns unity:
\begin{align}
\sum_{f}J_{j\to f}\left(\mu^2;k_\perp^2,m_b^2\right) = 1\,.
\end{align}
We are still allowed to choose any renormalization scale $\mu$, as the total cross section is $\mu$-independent.  Choosing $\mu = p_{T,J}R$, the sum rule takes the very simple form
\begin{align}
\sigma^\text{(NLO)} = \sum_f \sigma_{pp\to f} =\sum_{j} H_{pp\to j}\left(\{p_{T,J},R\};\mu^2\right) = \sum_j \left(
\sigma_{pp\to j}^{(0)} + \frac{\alpha_s}{2\pi}\sigma_{pp\to j}^{(1)}
\right)\,.
\end{align}
We had already described how to extract the light parton flavor contributions at one-loop.  The bottom quark contribution $\sigma_{pp\to b}^{(1)}$ is then fixed by this sum rule.

So far, this just enables consistent resummation to NLL accuracy.  For complete matching to NLO, including all power corrections to the factorization theorem, we need to calculate the NLO cross section for WTA bottom flavor jets, $\sigma^\text{(NLO)}_{pp\to b}$.  The power correction terms, those beyond the factorization theorem present at next-to-leading order, are isolated by subtraction of the factorization theorem from this cross section:
\begin{align}
\sigma^\text{(NLO,power corr.)}_{pp\to b} = \sigma^\text{(NLO)}_{pp\to b} - \sigma_{pp\to b}^{(0)}  - \frac{\alpha_s}{2\pi}\sigma_{pp\to b}^{(1)} - \frac{\alpha_s}{2\pi}\sum_j \sigma_{pp\to j}^{(0)}\left(\gamma_{j\to q}^{(1)}\log\frac{p_{T,J}^2R^2}{k_\perp^2}+c_{j\to b}^{(1)}\right)\,.
\end{align}
The resummed and matched cross section at NLO+NLL accuracy is then defined via
\begin{align}
\sigma^\text{(NLO+NLL)}_{pp\to b} = \sum_j H_{pp\to j}\left(\{p_{T,J},R\};\mu^2\right)J_{j\to b}\left(\mu^2;k_\perp^2,m_b^2\right)+\sigma^\text{(NLO,power corr.)}_{pp\to b}\,.
\end{align}
This expression will be our ultimate prediction for the cross section with the WTA flavor prescription.

\section{Massive jet functions at one-loop}\label{sec:massivejet}

While most ingredients of the factorization theorem for NLL resummation have been previously calculated, the non-trivial mass of the bottom quark introduces genuine novel contributions that need to be determined. In this section, we present necessary calculations for massive quark jet functions through one-loop accuracy.  We work in the quasi-collinear limit in which we assume that the relative transverse momentum scale of the WTA flavor algorithm $k_\perp$ and the mass of the quark $m_b$ are parametrically smaller than any hard scale in the process.  Further, we assume that $k_\perp$ and $m_b$ are comparable, and we will keep arbitrary dependence on the dimensionless ratio $m_b/k_\perp$.

Collinear two particle phase space can be expressed in terms of a longitudinal momentum fraction $z$ and the relative transverse momentum $p_\perp$ between the two particles, as
\begin{align}
d\Pi_2^{\text{(coll)}} = \frac{(4\pi)^\epsilon}{16\pi^2\,\Gamma(1-\epsilon)}\,\frac{dz}{z(1-z)}\,dp_\perp^2\,(p_\perp^2)^{-\epsilon}\,.
\end{align}
Here, we use dimensional regularization in which $d=4-2\epsilon$ and we will eventually use the $\overline{\text{MS}}$ prescription to absorb $\log(4\pi)$ and Euler-Mascheroni constant $\gamma_E$ factors.  Relative transverse momentum is related to the invariant mass of the two particles $i$ and $j$ through
\begin{align}
(p_i+p_j)^2 = m_i^2+m_j^2+2p_i\cdot p_j = \frac{(1-z)m_i^2+zm_j^2+p_\perp^2}{z(1-z)}\,,
\end{align}
where at right we have kept all terms at leading power in the quasi-collinear limit.

In the limit that massive particles $i$ and $j$ become collinear, a generic $n$-particle tree-level squared matrix element factorizes as
\begin{align}
|{\cal M}_{1,\dotsc,i\parallel j,\dotsc,n}|^2&\to \frac{8\pi\mu^{2\epsilon}\alpha_s}{(p_i+p_j)^2-m_{(ij)}^2}\,P_{(ij)\to ij}\,|{\cal M}_{1,\dotsc,(ij),\dotsc,n}|^2+\cdots\\
&=z(1-z)\,\frac{8\pi\mu^{2\epsilon}\alpha_s}{(1-z)m_i^2+zm_j^2+p_\perp^2-z(1-z)m_{(ij)}^2}\,P_{(ij)\to ij}\,|{\cal M}_{1,\dotsc,(ij),\dotsc,n}|^2+\cdots\,.\nonumber
\end{align}
In this expression, $\mu$ is the renormalization scale, $(ij)$ is the progenitor particle that splits to $i$ and $j$, $|{\cal M}_{1,\dotsc,(ij),\dotsc,n}|^2$ is the squared matrix element in which $i$ and $j$ are replaced by their progenitor, and terms at higher power in the quasi-collinear limit are suppressed in the ellipses. $P_{(ij)\to ij}$ is the massive splitting function and the massive splitting functions we will need here are \cite{Catani:2000ef}
\begin{align}
P_{b\to bg} &= C_F\left(
\frac{1+z^2}{1-z}-\epsilon(1-z)-\frac{2z(1-z)m_b^2}{(1-z)^2m_b^2+p_\perp^2}
\right)\,,\\
P_{g\to b\bar b} &= T_R\left(
1-\frac{1}{1-\epsilon}\frac{2z(1-z)p_\perp^2}{m_b^2+p_\perp^2}
\right)\,,
\end{align}
where the massive quark is the bottom, $b$.  $C_F=4/3$ is the quadratic Casimir of the fundamental representation of SU(3) color and $T_R = 1/2$ is the normalization of the fundamental representation.

\subsection{Splitting with an initial massive quark}

For predictions of bottom quark WTA flavor, there are two one-loop jet functions that will need to be modified to account for mass.  The first is the $b\to b$ transition.  By unitarity, this is simply related to the $b\to g$ transition, and the latter is easier to calculate, so that is what we will do first.  With the results above, the one-loop $b\to g$ jet function is
\begin{align}
J_{b\to g}^{(1)} &= \frac{\alpha_s C_F}{2\pi}\frac{\mu^{2\epsilon}(4\pi)^\epsilon}{\Gamma(1-\epsilon)}\int_0^1dz\int_0^\infty dp_{\perp}^2\,\frac{(p_\perp^2)^{-\epsilon}}{(1-z)^2m_Q^2+p_\perp^2}\left(
\frac{1+z^2}{1-z}-\epsilon(1-z)-\frac{2z(1-z)m_b^2}{(1-z)^2m_b^2+p_\perp^2}
\right)\\
&\hspace{7cm}\times\Theta\left(
\frac{1}{2}-z
\right)\Theta\left(\frac{p_\perp^2}{(1-z)^2}-k_\perp^2\right)\nonumber\\
&=  J_{q\to g}^{(1)} + \frac{\alpha_s C_F}{2\pi}\left[
\left(
-\frac{5}{8}+2\log 2
\right)\log\frac{k_\perp^2}{k_\perp^2+m_b^2}+\left(
1-2\log 2
\right)\frac{m_b^2}{k_\perp^2+m_b^2}
\right]\,.\nonumber
\end{align}
The first line is the integral of the appropriate quasi-collinear splitting function on phase space, and the second line is the restriction of the WTA flavor algorithm with $k_T$ clustering: the gluon must be sufficiently hard ($1-z>1/2$) and must be resolved from the bottom quark with relative transverse momentum larger than $k_\perp$.  On the final line, we have extracted the jet function with a massless quark $q$, and isolated the contribution that is non-zero only with non-zero $m_b$.  As we assume that $k_\perp \sim m_b$, we never consider the hierarchy $k_\perp \ll m_b$, so this massive contribution is non-singular and considered a contribution to the low-scale constant of the renormalized jet function.

By unitarity, the jet function for the transition $b\to b$ is
\begin{align}
J_{b\to b}^{(1)} &=  J_{q\to q}^{(1)} - \frac{\alpha_s C_F}{2\pi}\left[
\left(
-\frac{5}{8}+2\log 2
\right)\log\frac{k_\perp^2}{k_\perp^2+m_b^2}+\left(
1-2\log 2
\right)\frac{m_b^2}{k_\perp^2+m_b^2}
\right]\,.
\end{align}
Again, we have extracted the jet function describing the massless quark-to-quark transition, and isolated the mass-dependent contribution.  These results are collected in App.~\ref{app:summanom}, along with the corresponding anomalous dimensions and massless low-scale constants.

\subsection{Splitting with an initial gluon}

The second jet function we need to consider is for the $g\to b$ transition.  With the corresponding quasi-collinear splitting function, this jet function is
\begin{align}
J_{g\to b}^{(1)} &= \frac{\alpha_s T_R}{2\pi}\frac{\mu^{2\epsilon}(4\pi)^\epsilon}{\Gamma(1-\epsilon)}\int_0^{1/2}dz\int_{(1-z)^2k_\perp^2}^\infty dp_{\perp}^2\,\frac{(p_\perp^2)^{-\epsilon}}{m_b^2+p_\perp^2}\left(
1-\frac{1}{1-\epsilon}\frac{2z(1-z)p_\perp^2}{m_b^2+p_\perp^2}
\right)\\
&=J_{g\to q}^{(1)}+\frac{\alpha_s }{2\pi}\frac{T_R}{3}\left[
-5\frac{m_b^2}{k_\perp^2}+2\frac{m_b}{k_\perp}\left(5\frac{m_b^2}{k_\perp^2}-3\right)\left(
\cot^{-1}\left(\frac{m_b}{k_\perp}\right)-\cot^{-1}\left(\frac{2m_b}{k_\perp}\right)
\right)\right.\nonumber\\
&\hspace{8cm}\left.-\,6\frac{m_b^2}{k_\perp^2}\log\frac{1+4\frac{m_b^2}{k_\perp^2}}{4+4\frac{m_b^2}{k_\perp^2}}+\log\frac{1+4\frac{m_b^2}{k_\perp^2}}{\left(1+\frac{m_b^2}{k_\perp^2}\right)^2}
\right]\nonumber\,.
\end{align}
As with the $b\to b$ transition above, we have extracted the massless jet function corresponding to the transition $g\to b$ and the contribution from non-zero value of $m_b$.  This result is also collected in App.~\ref{app:summanom}.

\section{Resummed and matched predictions}\label{sec:resumpred}

With all necessary pieces established for resummation to NLL accuracy, we can make predictions.  Motivated by the measurements that LHCb has already made on jets with the WTA flavor algorithm, we select our jets to have the kinematics from that of Ref.~\cite{LHCb:2025tvf}.  We find jets with the anti-$k_T$ algorithm \cite{Cacciari:2008gp} with a radius of $R = 0.5$.  We keep jets if they lie in the pseudorapidity bin $\eta_J\in[2.5,4]$, which we note is asymmetric because the LHCb experiment is not reflection symmetric along the colliding beams.  On selected jets, we define flavor through the WTA algorithm, and terminate the reclustering at a scale of $k_\perp = 5$ GeV.

Fixed-order predictions for these jets through NLO are generated with \textsc{Sherpa} 3~\cite{Sherpa:2024mfk}.
\textsc{Sherpa} provides matrix elements at tree level through the internal generators \textsc{Amegic} \cite{Krauss:2001iv} and \textsc{Comix} \cite{Gleisberg:2008fv}, and automates the Catani-Seymour dipole subtraction method \cite{Catani:1996vz}. Virtual corrections are obtained from {\sc OpenLoops} \cite{Buccioni:2019sur} that works based on Refs.~\cite{Denner:2016kdg,vanHameren:2010cp}.
We work in a 4 flavor scheme using the \texttt{CT18NNLO\_NF4} parton distribution function set \cite{Hou:2019efy}.
Bottom quarks hence appear only in the final state, and we can use the extension of the subtraction method to massive quarks \cite{Catani:2002hc}.
We use \textsc{Rivet} \cite{Bierlich:2024vqo} to analyze events, which in turn uses \textsc{FastJet} \cite{Cacciari:2011ma} for jet clustering. Within {\sc Sherpa}, the default value of the bottom mass is $m_b=4.92$ GeV, which is the value we use in evaluating the bottom quark's jet function in the factorization theorem.  We select jets with pseudorapidity $\eta_J\in[2.5,4]$ and with transverse momenta in the range of $p_{T,J}\in[10,120]$ GeV, and in each transverse momentum bin, measure the cross section for WTA bottom flavored jets, as we have defined in this paper.

\begin{figure}[t!]
\begin{center}
\includegraphics[width=0.45\textwidth]{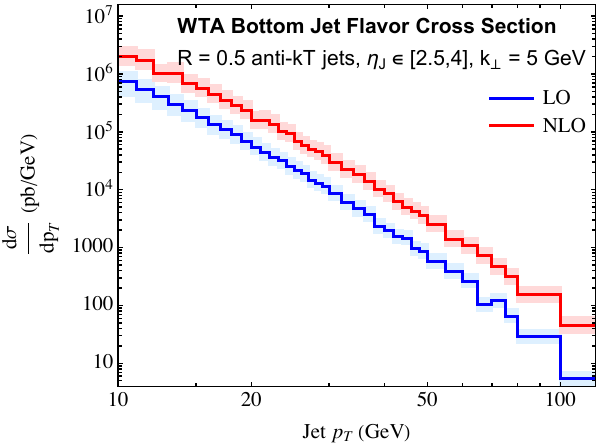} \ \ \ 
\includegraphics[width=0.45\textwidth]{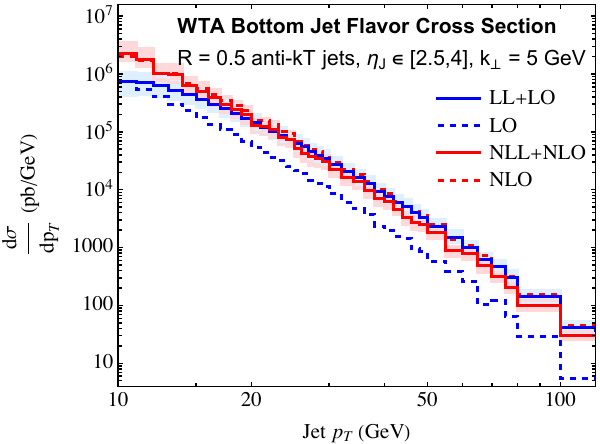} 
\caption{\label{fig:nlonll} Plots of our predictions of the WTA bottom flavor cross section as a function of jet transverse momentum.  We analyze $R=0.5$ anti-$k_T$ jets that lie in the pseudorapidity range $\eta_J\in[2.5,4]$ and the WTA subjet scale is set to $k_\perp = 5$ GeV. {\sc Sherpa} 3 is used to derive fixed-order predictions, and we use $m_b = 4.92$ GeV everywhere. Perturbative scale variations are represented by shaded bands. Left: LO and NLO distributions. Right: LL+LO and NLL+NLO resummed and matched distributions. For comparison, the pure LO and NLO distributions are shown as well.}
\end{center}
\end{figure}

The results of our predictions are displayed in Fig.~\ref{fig:nlonll}.  First, at left, we plot LO and NLO WTA bottom flavor cross sections. Central values are displayed in solid lines, and the shaded region about them are indicative of scale variations, defined by varying the factorization and renormalization scales within {\sc Sherpa} up and down independently by a factor of two, and then taking the envelope. The NLO cross section is larger than the LO cross section by nearly a factor of 10, well outside what can be described by scale variations.  At LO, bottom quarks can only be produced promptly and must be relatively widely separated in angle.  At NLO, however, a new process is possible in which a final state gluon can be produced that splits to a relatively collinear $b\bar b$ pair, and one of the bottom quarks is aligned with the WTA axis of the jet.

This interpretation is validated at right in Fig.~\ref{fig:nlonll}.  Here, we plot resummed and matched distributions at LL+LO and NLL+NLO accuracy, through the matching procedure described earlier.  To extract the hard function in the WTA flavor factorization theorem, we have additionally generated LO and NLO events in {\sc Sherpa} with a WTA subjet scale set to $k_\perp = 100$ MeV.  On this plot, matched and resummed distributions are displayed with solid lines, while pure fixed order predictions are displayed as dashed lines, for comparison.  The shaded band around the resummed and matched predictions is again representative of perturbative scale variations. Here, the band is defined by the envelope of varying the factorization and renormalization scales within {\sc Sherpa} for both extracting the hard function and for matching to LO or NLO.  Variation of the scales within the WTA flavor factorization theorem itself produces negligible changes to the predictions.

On this plot, we note that the LL+LO prediction smoothly interpolates between the LO and NLO predictions at low and high transverse momentum, respectively.  At low transverse momentum, logarithms in the ratio $k_\perp/p_{T,J}$ are small, and the factorization theorem has very little effect on the cross section.  By contrast, at high transverse momentum, collinear $g\to b\bar b$ splittings are a major or even dominant contribution to the cross section.  This collinear splitting is included at LL accuracy and justifies that, indeed, this is responsible for the large difference of the NLO cross section from the LO cross section.

The NLL+NLO cross section remains very close to the NLO cross section, except for in the highest transverse momentum bins.  Beyond NLO, there are no new, dominant production mechanisms for bottom flavor jets, and so perturbative predictions should stabilize around this distribution. At the highest transverse momentum, where logarithms of the ratio $k_\perp/p_{T,J}$ are largest, resummation apparently slightly reduces the WTA bottom flavor cross section.  However, the reduction of the cross section is still consistent within scale variations through this order.  Higher perturbative orders may be necessary to establish if this reduction from resummation is a robust effect.

\section{Conclusions}\label{sec:concs}

With the factorization theorem for WTA jet flavor, and some new results for massive quarks, we have presented predictions for WTA bottom flavored jets resummed to next-to-leading logarithmic accuracy and matched to next-to-leading order in perturbative QCD.  Our particular results have been couched in the context of the kinematics and jet algorithm parameters of a potential measurement by the LHCb collaboration, as they had made the first measurements of WTA flavor jets \cite{LHCb:2025tvf}.

To extend these results to higher perturbative accuracy, specifically within the factorization theorem, remains a significant challenge.  Because the WTA axis is insensitive to soft emissions, only resummation of collinear logarithms is needed.  To extend beyond NLL, to next-to-next-to-leading logarithmic accuracy, would require calculation of three-loop anomalous dimensions, which could be done with massless three-loop splitting functions \cite{Badger:2004uk,Bern:2004cz,Catani:2003vu,Badger:2015cxa,DelDuca:2019ggv,DelDuca:2020vst,Czakon:2022fqi}. The necessary massive quark corrections to the WTA flavor jet function could be calculated with massive $1\to 3$ splitting functions, which themselves have been recently calculated \cite{Dhani:2023uxu,Craft:2023aew,Hoche:2025vto}.  Contributions to the hard function, or correspondingly fixed-order corrections at next-to-next-to-leading order (NNLO), from massless partons is likely feasible from public codes, e.g, Ref.~\cite{NNLOJET:2025rno}.  Including full bottom mass effects at NNLO is currently beyond state-of-the-art, but it is expected that mass effects at this order are rather small.  We hope these predictions inspire direct comparison with experimental measurement and pursuing higher precision in the future.

\acknowledgements

We thank Ezra Lesser for motivation and discussions and Simone Marzani for extensive discussions. Claude Opus 5 was used to set up and monitor Monte Carlo production. No AI tools were used in any other aspect of the preparation of this manuscript: calculations, writing, and plotting were done exclusively by the authors.

\appendix

\section{Summary of anomalous dimensions and low-scale constants}\label{app:summanom}

In this appendix, we collect results necessary for NLL resummation of the WTA bottom jet flavor.  We can write the QCD $\beta$-function, the WTA flavor anomalous dimension $\gamma$, and the low-scale constants $c$ as series in $\alpha_s$ as
\begin{align}
\beta(\alpha_s) &=\mu^2\frac{\partial\alpha_s}{\partial\mu^2}= -\alpha_s\sum_{n=0}^\infty \beta_n\left(
\frac{\alpha_s}{2\pi}
\right)^{n+1}\,,\\
\gamma(\alpha_s) &= \sum_{n=1}^\infty \gamma^{(n)}\left(
\frac{\alpha_s}{2\pi}
\right)^n\,,\\
c(\alpha_s) &= \sum_{n=1}^\infty c^{(n)}\left(
\frac{\alpha_s}{2\pi}
\right)^n\,.
\end{align}
The first two coefficients of the $\beta$-function are \cite{Caswell:1974gg,Jones:1974mm,Egorian:1978zx}
\begin{align}
&\beta_0=\frac{11}{6}C_A-\frac{2}{3}T_Rn_f\,,
&\beta_1=\frac{17}{6}C_A^2-T_Rn_f\left(
C_F+\frac{5}{3}C_A
\right)\,.
\end{align}
$C_A = 3$ is the quadratic Casimir of the adjoint representation of SU(3) color.

The one- \cite{Caletti:2022glq,Larkoski:2023upz} and two-loop \cite{Larkoski:2024nub} coefficients of the anomalous dimensions are:
\begin{align}
&\gamma_{g\to q}^{(1)} =\frac{T_R}{3}\,,\\
&\gamma_{q\to g}^{(1)} = C_F\left(
-\frac{5}{8}+2\log 2
\right)\,,\\
&\gamma_{g\to q}^{(2)}=T_R\left[
C_F\left(
-\frac{377}{288}-\frac{25}{36}\log 2+\frac{\pi^2}{9}-1.276
\right)+\,C_A\left(
\frac{11}{54}-\frac{11}{9}\log 2+\frac{\pi^2}{18}+0.738
\right)
\right]\,,\\
&\gamma_{q\to g}^{(2)}=C_F\left[
C_F\left(
\frac{21}{64}+\frac{45}{32}\log 2+\frac{13}{16}\pi^2+\frac{\log^2 2}{2}+\frac{\pi^2}{3}\log 2+\frac{8}{3}\log^3 2-\frac{9}{2}\zeta_3+1.17
\right)\right.\\
&\hspace{3cm}\left.+\,C_A\left(
-\frac{65}{72}+\frac{431}{24}\log 2-\frac{4}{9}\pi^2-\frac{31}{6}\log^2 2-\frac{5}{3}\pi^2\log 2+4\zeta_3 - 1.499
\right)
\right]\nonumber\\
&\gamma_{q\to q'}^{(2)}=C_F T_R\left(
\frac{43}{144}-\frac{107}{36}\log 2+\frac{\pi^2}{9}+\frac{2}{3}\log^2 2-0.0446
\right)\,,\\
&\gamma_{q\to \bar q}^{(2)}=C_F\left[
T_R\left(
\frac{43}{144}-\frac{107}{36}\log 2+\frac{\pi^2}{9}+\frac{2}{3}\log^2 2-0.0761
\right)-0.00758\left(C_F-\frac{C_A}{2}\right)
\right] \,.
\end{align}
Note that some one-loop anomalous dimensions vanish: $\gamma_{q\to q'}^{(1)}=\gamma_{q\to \bar q}^{(1)}=0$.  All other anomalous dimensions are fixed by probability conservation which enforces
\begin{align}
&0=\gamma_{q\to q} +\gamma_{q\to g}+2(n_f-1)\gamma_{q\to q'}+\gamma_{q\to \bar q}\,, &0=\gamma_{g\to g} +2n_f \gamma_{g\to q}\,.
\end{align}

The one-loop coefficients of the massless constants are \cite{Larkoski:2023upz}:
\begin{align}
&c_{q\to q}^{(1)} =-c_{q\to g}^{(1)}= C_F\left(
2-\frac{7}{4}\log 2-2\log^2 2
\right)\,,\\
 &c_{g\to g}^{(1)} =-2n_f c_{g\to q}^{(1)}=n_f T_R\left(
-\frac{17}{18}+\frac{4}{3}\log 2
\right)\,.
\end{align}
The necessary massive contributions to the constants calculated in this paper are:
\begin{align}
c_{b\to b}^{(1)}\left(\frac{m_b^2}{k_\perp^2}\right)  &=C_F\left[\left(
-\frac{5}{8}+2\log 2
\right)\log\left(
1+\frac{m_b^2}{k_\perp^2}
\right)-(1-2\log 2)\frac{m_b^2}{k_\perp^2+m_b^2}\right]\,,\\
c_{g\to b}^{(1)}\left(\frac{m_b^2}{k_\perp^2}\right) &= \frac{T_R}{3}\left[
-5\frac{m_b^2}{k_\perp^2}+2\frac{m_b}{k_\perp}\left(5\frac{m_b^2}{k_\perp^2}-3\right)\left(
\cot^{-1}\left(\frac{m_b}{k_\perp}\right)-\cot^{-1}\left(\frac{2m_b}{k_\perp}\right)
\right)\right.\\
&\hspace{6cm}\left.-\,6\frac{m_b^2}{k_\perp^2}\log\frac{1+4\frac{m_b^2}{k_\perp^2}}{4+4\frac{m_b^2}{k_\perp^2}}+\log\frac{1+4\frac{m_b^2}{k_\perp^2}}{\left(1+\frac{m_b^2}{k_\perp^2}\right)^2}
\right]\,.\nonumber
\end{align}
These are added to the corresponding massless constant to produce the complete massive constant with power counting of $k_\perp \sim m_b$.

\section{Quark jet function solution to renormalization group evolution}\label{app:jetfunctionRGsol}

In this appendix, we present the solution to the renormalization group evolution of jet functions that describe evolution from any parton in the UV to a quark in the IR.  The jet function for evolution to a gluon in the IR was presented in Ref.~\cite{Larkoski:2023upz}, but this result is not needed for predicting rates for bottom WTA flavored jets, so we will not review it here.  

We will denote the quark of interest as $b$, and the jet functions for this transition evolve through coupled linear equations.  The renormalization group equations for the quark in the IR are
\begin{align}
&\frac{\partial}{\partial \alpha_s}\left(\begin{array}{c}
J_{b\to b}\left(\alpha_s,\alpha_s(k_\perp^2)\right)\\
J_{\bar b\to b}\left(\alpha_s,\alpha_s(k_\perp^2)\right)\\
J_{q'\to b}\left(\alpha_s,\alpha_s(k_\perp^2)\right)\\
J_{g\to b}\left(\alpha_s,\alpha_s(k_\perp^2)\right)
\end{array}\right)\\
&\hspace{3cm}=\frac{1}{\beta(\alpha_s)}\left(
\begin{array}{cccc}
\gamma_{q\to q} &\gamma_{q\to\bar q}&2(n_f-1)\gamma_{q\to q'} &\gamma_{q\to g}\\
\gamma_{q\to \bar q} &\gamma_{q\to q}&2(n_f-1)\gamma_{q\to q'} &\gamma_{q\to g}\\
\gamma_{q\to q'} &\gamma_{q\to q'}&-\gamma_{q\to g}-2\gamma_{q\to q'} &\gamma_{q\to g}\\
\gamma_{g\to q} &\gamma_{g\to q}&2(n_f-1)\gamma_{g\to q} &-2n_f\gamma_{g\to q}
\end{array}
\right)\left(\begin{array}{c}
J_{b\to b}\left(\alpha_s,\alpha_s(k_\perp^2)\right)\\
J_{\bar b\to b}\left(\alpha_s,\alpha_s(k_\perp^2)\right)\\
J_{q'\to b}\left(\alpha_s,\alpha_s(k_\perp^2)\right)\\
J_{g\to b}\left(\alpha_s,\alpha_s(k_\perp^2)\right)
\end{array}\right)\,.\nonumber
\end{align}
The eigenvalues of the matrix are:
\begin{align}
\gamma_{q,\text{WTA}_0} &\equiv 0\,,\\
\gamma_{q,\text{WTA}_1} &\equiv \gamma_{g\to g}-\gamma_{q\to g}\,,\\
\gamma_{q,\text{WTA}_2} &\equiv \gamma_{q\to q}-\gamma_{q\to\bar q}\,,\\
\gamma_{q,\text{WTA}_3} &\equiv -2n_f \gamma_{q\to q'}-\gamma_{q\to g}\,.
\end{align}
The 0 eigenvalue ensures probability conservation under evolution.

Resummation is accomplished through exponentiation of the eigenvalues, which has the general form
\begin{align}
U(\alpha_s(\mu_J^2),\alpha_s) = \exp\left[
\int_{\alpha_s(\mu_J^2)}^{\alpha_s} \frac{d\alpha}{\beta(\alpha)}\left(\gamma_1(\alpha)-\gamma_2(\alpha)\right)
\right]\,.
\end{align}
Here $\gamma_1$ and $\gamma_2$ are appropriate anomalous dimensions.  For NLL resummation, we need the two-loop $\beta$-function and the two-loop anomalous dimensions.  For NLL resummation, the exponent of the renormalization factor can be expanded to produce
\begin{align}
\int_{\alpha_s(\mu_J^2)}^{\alpha_s} \frac{d\alpha}{\beta(\alpha)}\left(\gamma_1(\alpha)-\gamma_2(\alpha)\right) &= -\int_{\alpha_s(\mu_J^2)}^{\alpha_s} \frac{d\alpha}{\frac{\alpha^2}{2\pi}\beta_0\left(1+\frac{\beta_1}{\beta_0}\frac{\alpha}{2\pi}\right)}\frac{\alpha}{2\pi}\left(\gamma_1^{(1)}+\gamma_1^{(2)}\frac{\alpha}{2\pi}-\gamma_2^{(1)}-\gamma_2^{(2)}\frac{\alpha}{2\pi}\right)\\
&\to-\frac{1}{\beta_0}\int_{\alpha_s(\mu_J^2)}^{\alpha_s}\frac{d\alpha}{\alpha}\left[
\gamma_1^{(1)}-\gamma_2^{(1)}+\frac{\alpha}{2\pi}\left(
\gamma_1^{(2)}-\gamma_2^{(2)}-\frac{\beta_1}{\beta_0}(\gamma_1^{(1)}-\gamma_2^{(1)})
\right)
\right]\nonumber\\
&=-\frac{1}{\beta_0}\left[
(\gamma_1^{(1)}-\gamma_2^{(1)})\log\frac{\alpha_s}{\alpha_s(\mu_J^2)}+\left(
\gamma_1^{(2)}-\gamma_2^{(2)}-\frac{\beta_1}{\beta_0}(\gamma_1^{(1)}-\gamma_2^{(1)})
\right)\frac{\alpha_s-\alpha_s(\mu_J^2)}{2\pi}
\right]\nonumber\,,
\end{align}
where, using the notation of the previous appendix, $\gamma^{(n)}$ is the $n$th order in $\alpha_s$ coefficient of the anomalous dimension.

The left eigenvectors and their corresponding eigenvalues of the matrix in the renormalization group evolution are:
\begin{align}
\vec v_0 &= \left(
1\,\,\,1\,\,\,2(n_f-1)\,\,\,-\frac{2n_f\gamma_{q\to g}}{\gamma_{g\to g}}
\right)\,,\qquad \lambda_0 = 0\,,\\
\vec v_1 &= \left(
1\,\,\,1\,\,\,2(n_f-1)\,\,\,-2n_f
\right)\,,\qquad \lambda_1 = \gamma_{g\to g}-\gamma_{q\to g}\,,\\
\vec v_2 &= \left(
1\,\,\,-1\,\,\,0\,\,\,0
\right)\,,\qquad \lambda_2 = \gamma_{q\to q}-\gamma_{q\to \bar q}\,,\\
\vec v_3 &= \left(
1\,\,\,1\,\,\,-2\,\,\,0
\right)\,,\qquad \lambda_3 =-2n_f\gamma_{q\to q'} -\gamma_{q\to g}\,.
\end{align}
We can then use these eigenvectors to project the renormalization group evolution onto a set of decoupled differential equations.  Note that we can only do this with the three eigenvectors that have non-zero eigenvalues in general.  Performing the projection, we find the three homogeneous differential equations:
\begin{align}
&\frac{\partial}{\partial\alpha_s}\left[
J_{b\to b}(\alpha_s,\alpha_s(k_\perp^2))+J_{\bar b\to b}(\alpha_s,\alpha_s(k_\perp^2))+2(n_f-1)J_{q'\to b}(\alpha_s,\alpha_s(k_\perp^2))-2n_fJ_{g\to b}(\alpha_s,\alpha_s(k_\perp^2))
\right] \\
&\hspace{0cm}= \frac{\gamma_{g\to g}-\gamma_{q\to g}}{\beta(\alpha_s)}\left[
J_{b\to b}(\alpha_s,\alpha_s(k_\perp^2))+J_{\bar b\to b}(\alpha_s,\alpha_s(k_\perp^2))+2(n_f-1)J_{q'\to b}(\alpha_s,\alpha_s(k_\perp^2))-2n_fJ_{g\to b}(\alpha_s,\alpha_s(k_\perp^2))
\right]\,,\nonumber\\
&\hspace{-0.15cm}\frac{\partial}{\partial\alpha_s}\left[
J_{b\to b}(\alpha_s,\alpha_s(k_\perp^2))-J_{\bar b\to b}(\alpha_s,\alpha_s(k_\perp^2))\right]=\frac{\gamma_{q\to q}-\gamma_{q\to \bar q}}{\beta(\alpha_s)}\left[
J_{b\to b}(\alpha_s,\alpha_s(k_\perp^2))-J_{\bar b\to b}(\alpha_s,\alpha_s(k_\perp^2))\right]\,,\\
&\frac{\partial}{\partial\alpha_s}\left[
J_{b\to b}(\alpha_s,\alpha_s(k_\perp^2))+J_{\bar b\to b}(\alpha_s,\alpha_s(k_\perp^2))-2J_{q'\to b}(\alpha_s,\alpha_s(k_\perp^2))
\right] \\
&\hspace{3cm}= \frac{-2n_f\gamma_{q\to q'}-\gamma_{q\to g}}{\beta(\alpha_s)}\left[
J_{b\to b}(\alpha_s,\alpha_s(k_\perp^2))+J_{\bar b\to b}(\alpha_s,\alpha_s(k_\perp^2))-2J_{q'\to b}(\alpha_s,\alpha_s(k_\perp^2))
\right]\,.\nonumber
\end{align}
For the final necessary equation, we can construct any other linear combination of jet functions.  The resulting differential equation will not be an eigenvalue equation, but can be solved once the other solutions are known.  We choose to use the renormalization group evolution equation for the $g\to b$ transition itself, where
\begin{align}
&\frac{\partial}{\partial \alpha_s}J_{g\to b}(\alpha_s,\alpha_s(k_\perp^2)) \\
&\hspace{1cm}= \frac{\gamma_{g\to q}}{\beta(\alpha_s)}\left[
J_{b\to b}(\alpha_s,\alpha_s(k_\perp^2))+J_{\bar b\to b}(\alpha_s,\alpha_s(k_\perp^2))+2(n_f-1)J_{q'\to b}(\alpha_s,\alpha_s(k_\perp^2))-2n_fJ_{g\to b}(\alpha_s,\alpha_s(k_\perp^2))
\right]\,.\nonumber
\end{align}

The solutions of the eigenvector differential equations are
\begin{align}
&J_{b\to b}(\alpha_s,\alpha_s(k_\perp^2))+J_{\bar b\to b}(\alpha_s,\alpha_s(k_\perp^2))+2(n_f-1)J_{q'\to b}(\alpha_s,\alpha_s(k_\perp^2))-2n_fJ_{g\to b}(\alpha_s,\alpha_s(k_\perp^2))\\
&\hspace{0cm}=\left[
J_{b\to b}(\alpha_s(\mu_J^2),\alpha_s(k_\perp^2))+J_{\bar b\to b}(\alpha_s(\mu_J^2),\alpha_s(k_\perp^2))+2(n_f-1)J_{q'\to b}(\alpha_s(\mu_J^2),\alpha_s(k_\perp^2))-2n_fJ_{g\to b}(\alpha_s(\mu_J^2),\alpha_s(k_\perp^2))
\right]\nonumber\\
&\hspace{7cm}\times\exp\left[
\int_{\alpha_s(\mu_J^2)}^{\alpha_s}\frac{d\alpha}{\beta(\alpha)}\left(
\gamma_{g\to g}-\gamma_{q\to g}
\right)
\right]\nonumber\\
&J_{b\to b}(\alpha_s,\alpha_s(k_\perp^2))-J_{\bar b\to b}(\alpha_s,\alpha_s(k_\perp^2))\\
&\hspace{1cm}=\left[
J_{b\to b}(\alpha_s(\mu_J^2),\alpha_s(k_\perp^2))-J_{\bar b\to b}(\alpha_s(\mu_J^2),\alpha_s(k_\perp^2))
\right]\exp\left[
\int_{\alpha_s(\mu_J^2)}^{\alpha_s}\frac{d\alpha}{\beta(\alpha)}\left(
\gamma_{q\to q}-\gamma_{q\to \bar q}
\right)
\right]\nonumber\,,\\
&J_{b\to b}(\alpha_s,\alpha_s(k_\perp^2))+J_{\bar b\to b}(\alpha_s,\alpha_s(k_\perp^2))-2J_{q'\to b}(\alpha_s,\alpha_s(k_\perp^2))\\
&\hspace{0cm}=\left[
J_{b\to b}(\alpha_s(\mu_J^2),\alpha_s(k_\perp^2))+J_{\bar b\to b}(\alpha_s(\mu_J^2),\alpha_s(k_\perp^2))-2J_{q'\to b}(\alpha_s(\mu_J^2),\alpha_s(k_\perp^2))
\right]\exp\left[
\int_{\alpha_s(\mu_J^2)}^{\alpha_s}\frac{d\alpha}{\beta(\alpha)}\left(
-2n_f\gamma_{q\to q'}-\gamma_{q\to g}
\right)
\right]\,.
\nonumber
\end{align}
The differential equation for the $g\to b$ transition is then
\begin{align}
&\frac{\partial}{\partial \alpha_s}J_{g\to b}(\alpha_s,\alpha_s(k_\perp^2)) \\
&\hspace{-1cm}= \frac{\gamma_{g\to q}}{\beta(\alpha_s)}\left[
J_{b\to b}(\alpha_s(\mu_J^2),\alpha_s(k_\perp^2))+J_{\bar b\to b}(\alpha_s(\mu_J^2),\alpha_s(k_\perp^2))+2(n_f-1)J_{q'\to b}(\alpha_s(\mu_J^2),\alpha_s(k_\perp^2))-2n_fJ_{g\to b}(\alpha_s(\mu_J^2),\alpha_s(k_\perp^2))
\right]\nonumber\\
&\hspace{7cm}\times\exp\left[
\int_{\alpha_s(\mu_J^2)}^{\alpha_s}\frac{d\alpha}{\beta(\alpha)}\left(
\gamma_{g\to g}-\gamma_{q\to g}
\right)
\right]\,.\nonumber
\end{align}
Its solution is
\begin{align}\label{eq:inhomoeq}
&J_{g\to b}(\alpha_s,\alpha_s(k_\perp^2))=J_{g\to b}(\alpha_s(\mu_J^2),\alpha_s(k_\perp^2))\\
&\hspace{2cm}+\tilde J_b(\alpha_s(\mu_J^2),\alpha_s(k_\perp^2))\int_{\alpha_s(\mu_J^2)}^{\alpha_s}d\alpha\,\frac{\gamma_{g\to q}}{\beta(\alpha)}\,\exp\left[
\int_{\alpha_s(\mu_J^2)}^{\alpha}\frac{d\alpha'}{\beta(\alpha')}\left(
\gamma_{g\to g}-\gamma_{q\to g}
\right)
\right]\,,\nonumber
\end{align}
where we have introduced
\begin{align}
&\tilde J_b(\alpha_s(\mu_J^2),\alpha_s(k_\perp^2))\\
&\hspace{-0cm}\equiv
J_{b\to b}(\alpha_s(\mu_J^2),\alpha_s(k_\perp^2))+J_{\bar b\to b}(\alpha_s(\mu_J^2),\alpha_s(k_\perp^2))+2(n_f-1)J_{q'\to b}(\alpha_s(\mu_J^2),\alpha_s(k_\perp^2))-2n_fJ_{g\to b}(\alpha_s(\mu_J^2),\alpha_s(k_\perp^2))\,,\nonumber
\end{align}
for compactness.  In all expressions, we have written the general solution as the evolution from the boundary condition defined at the scale $\mu_J$.

Through two-loops, the integral factor in the expression of Eq.~\ref{eq:inhomoeq} is
\begin{align}
&\int_{\alpha_s(\mu_J^2)}^{\alpha_s}d\alpha\,\frac{\gamma_{g\to q}}{\beta(\alpha)}\,\exp\left[
\int_{\alpha_s(\mu_J^2)}^{\alpha}\frac{d\alpha'}{\beta(\alpha')}\left(
\gamma_{g\to g}-\gamma_{q\to g}
\right)
\right] \\
&\hspace{1cm}=-\frac{1}{\beta_0} \int_{\alpha_s(\mu_J^2)}^{\alpha_s}\frac{d\alpha}{\alpha}\,\left(
\gamma_{g\to q}^{(1)}+\frac{\alpha}{2\pi}\left(
\gamma_{g\to q}^{(2)}-\frac{\beta_1}{\beta_0}\gamma_{g\to q}^{(1)}
\right)
\right)\nonumber\\
&\hspace{2cm}\times\exp\left[-\frac{1}{\beta_0}\left(
(\gamma_{g\to g}^{(1)}-\gamma_{q\to g}^{(1)})\log\frac{\alpha}{\alpha_s(\mu_J^2)}+\left(
\gamma_{g\to g}^{(2)}-\gamma_{q\to g}^{(2)}-\frac{\beta_1}{\beta_0}(\gamma_{g\to g}^{(1)}-\gamma_{q\to g}^{(1)})
\right)\frac{\alpha-\alpha_s(\mu_J^2)}{2\pi}
\right)\right]\nonumber\,.
\end{align}
This can be expressed in closed-form in terms of incomplete Gamma functions, but in practice, is probably easiest to just evaluate numerically.

Finally, we need the boundary conditions for these solutions.  We assume that $\mu_J\sim k_\perp$, so there are no explicit large logarithms, so the boundary condition is the finite-order truncation.  Including all of the known anomalous dimensions and constants, the boundary conditions through two-loops that we use are:
\begin{align}
J_{b\to b}(\mu_J^2,k_\perp^2) &= 1+\frac{\alpha_s(\mu_J^2)}{2\pi}\left(
\gamma_{b\to b}^{(1)}\log\frac{\mu_J^2}{k_\perp^2}+c_{b\to b}^{(1)}
\right)\\
&\hspace{-1cm}+\left(\frac{\alpha_s(\mu_J^2)}{2\pi}
\right)^2\left(
\frac{\gamma_{b\to b}^{(1)}(\beta_0+\gamma_{b\to b}^{(1)})+\gamma_{b\to g}^{(1)}\gamma_{g\to b}^{(1)}}{2}\log^2\frac{\mu_J^2}{k_\perp^2} + \left(
(\beta_0  + \gamma_{b\to b}^{(1)})c_{b\to b}^{(1)}+\gamma_{b\to g}^{(1)}c_{g\to b}^{(1)} + \gamma_{b\to b}^{(2)}
\right)\log\frac{\mu_J^2}{k_\perp^2}
\right)\,.\nonumber
\end{align}
\begin{align}
J_{\bar b\to b}(\mu_J^2,k_\perp^2) &=\left(\frac{\alpha_s(\mu_J^2)}{2\pi}
\right)^2\left(
\frac{\gamma_{\bar b\to g}^{(1)}\gamma_{g\to b}^{(1)}}{2}\log^2\frac{\mu_J^2}{k_\perp^2} + \left(
 \gamma_{\bar b\to g}^{(1)}c_{g\to b}^{(1)} + \gamma_{\bar b\to b}^{(2)}
\right)\log\frac{\mu_J^2}{k_\perp^2}
\right)\,.
\end{align}
\begin{align}
J_{q'\to b}(\mu_J^2,k_\perp^2) &= \left(\frac{\alpha_s(\mu_J^2)}{2\pi}
\right)^2\left(
\frac{\gamma_{q'\to g}^{(1)}\gamma_{g\to b}^{(1)}}{2}\log^2\frac{\mu_J^2}{k_\perp^2} + \left(
\gamma_{q'\to g}^{(1)}c_{g\to b}^{(1)} + \gamma_{q'\to b}^{(2)}
\right)\log\frac{\mu_J^2}{k_\perp^2}
\right)\,.
\end{align}
\begin{align}
J_{g\to b}(\mu_J^2,k_\perp^2) &=\frac{\alpha_s(\mu_J^2)}{2\pi}\left(
\gamma_{g\to b}^{(1)}\log\frac{\mu_J^2}{k_\perp^2}+c_{g\to b}^{(1)}
\right)\\
&\hspace{-1cm}+\left(\frac{\alpha_s(\mu_J^2)}{2\pi}
\right)^2\left(
\frac{(\beta_0+\gamma_{g\to g}^{(1)}+\gamma_{b\to b}^{(1)})\gamma_{g\to b}^{(1)}}{2}\log^2\frac{\mu_J^2}{k_\perp^2} + \left(
(\beta_0 +\gamma_{g\to g}^{(1)})c_{g\to b}^{(1)} + \gamma_{g\to b}^{(1)}c_{b\to b}^{(1)} + \gamma_{g\to b}^{(2)}
\right)\log\frac{\mu_J^2}{k_\perp^2}
\right)\,.\nonumber
\end{align}

\bibliography{refs}

\end{document}